\documentclass[aps,prb,reprint,superscriptaddress,amsmath,amssymb]{revtex4-2}
\usepackage{graphicx}
\usepackage{bm}
\usepackage{booktabs}
\usepackage[colorlinks=true,citecolor=blue,linkcolor=blue,urlcolor=blue]{hyperref}
\usepackage{xcolor}
\begin{document}
\title{Many-Body Scars from Electron Choreography}
\author{Yunbo He}
\affiliation{Department of Physics, Harvard University, Cambridge, MA 02138, USA}
\affiliation{Department of Chemistry and Chemical Biology, Harvard University, Cambridge,
MA 02138, USA}

\author{Yicheng Zhuang}
\affiliation{Department of Physics, Harvard University, Cambridge, MA 02138, USA}
\affiliation{Department of Chemistry and Chemical Biology, Harvard University, Cambridge,
MA 02138, USA}

\author{Joonas Keski-Rahkonen}
\affiliation{Department of Physics, Harvard University, Cambridge, MA 02138, USA}
\affiliation{Department of Chemistry and Chemical Biology, Harvard University, Cambridge,
MA 02138, USA}

\author{Eric J. Heller}
\affiliation{Department of Physics, Harvard University, Cambridge, MA 02138, USA}
\affiliation{Department of Chemistry and Chemical Biology, Harvard University, Cambridge,
MA 02138, USA}

\begin{abstract}

Many-body scars, atypical eigenstates in chaotic many-body systems, have been extensively studied in spin systems.
Here, we show that the coordinated but unstable periodic motion of many particles in real space, which we refer to as choreography, can give rise to many-body scars.
We identify such scars in a system of interacting electrons under a strong magnetic field.
Unlike single-particle scars, these scars manifest themselves in electron-electron correlations rather than in the one-body density.
The scarred eigenstates exhibit enhanced overlaps with coherent states localized around the corresponding classical configurations.
Wavepackets initialized along these periodic orbits exhibit pronounced recurrences near the classical period.
We also find scars associated with unstable periodic motion where the electronic configuration oscillates over time.
Our results establish collective electron motion in real space as a mechanism for many-body scars.
\end{abstract}

\maketitle

\section{Introduction}


When electronic kinetic energy is suppressed,
Coulomb interactions can organize electrons into collective quantum states with distinct spatial structures.
A prominent example is Wigner crystallization,
in which electrons spontaneously develop crystalline order through their mutual repulsion \cite{Wigner1934}.
Unlike conventional crystals, the lattice of a Wigner crystal is formed by the electrons themselves,
making its spatial structure and collective dynamics direct manifestations of electronic correlations.
Advances in quantum materials and scanning probe microscopy have enabled real-space imaging of generalized Wigner crystals
in moiré superlattices \cite{Li2021Wigner} and magnetic-field-induced Wigner crystals in bilayer graphene \cite{Tsui2024Wigner}.
Such interaction-driven ordering is not limited to extended electron systems.
Electrons confined within individual moiré sites have been shown to form Wigner molecules,
which themselves assemble into Wigner molecular crystals \cite{Li2024WignerMolecule}.
These observations highlight the importance of few-electron configurations as building blocks of correlated quantum matter.

Much like conventional molecules, these few-electron systems possess internal degrees of freedom associated with their geometry and collective rotational and vibrational motion.
These degrees of freedom give rise to rich excitation spectra beyond the single-particle description of confined electrons.
Signatures of such molecular excitations have been observed through inelastic light scattering in semiconductor quantum dots \cite{Kalliakos2008}.
The spatial structures of Wigner crystals and molecules have traditionally been studied from an energetic perspective,
using methods ranging from classical energy minimization to quantum Monte Carlo calculations \cite{Tanatar1989,Bedanov1994,Harju2002}.
The resulting equilibrium configurations provide a natural starting point for understanding collective excitations.
However, regular collective motion is not restricted to energetically favorable configurations.
Even a regular polygon of interacting particles undergoing rigid rotation can be dynamically unstable against small distortions.

The stability of such rotating configurations was studied nearly 150 years ago by Lord Kelvin and J. J. Thomson in the context of interacting point vortices \cite{Kelvin1878,Thomson1883,Kurakin2002}. Closely related dynamics arise in interacting electron systems under strong magnetic fields, where the motion of electronic guiding centers shares the same Hamiltonian structure as point-vortex dynamics, despite their different interactions. Although small perturbations can grow exponentially and disrupt the spatial order of unstable rotating configurations, their underlying geometry can still be encoded in quantum eigenstates.

A striking example is quantum scarring, where certain eigenstates exhibit enhanced probability density near classically unstable periodic orbits~\cite{Heller1984}.
Early studies of doubly excited helium revealed signatures of unstable classical periodic motion in correlated two-electron wavefunctions~\cite{Rost1991,Ezra1991}.
Quantum scarring has also been identified in systems of interacting particles~\cite{Papoular2023} and in collective modes of the Bose--Hubbard model~\cite{Hummel2023}.
In parallel, the observation of persistent oscillations in Rydberg atom arrays has stimulated extensive interest in quantum many-body scars and their connection to weak ergodicity breaking~\cite{Bernien2017,Turner2018,Serbyn2021}.
While much of the research on many-body scars has focused on spin or lattice models,
considerably less attention has been paid to scars arising from the collective motion of interacting electrons in continuous space.

Here, we identify many-body scars arising from electron choreography,
in which the electrons collectively follow classically unstable periodic orbits in real space.
We consider a finite cluster of electrons with Coulomb interactions in two dimensions under a strong magnetic field.
The Coulomb-driven motion of electronic guiding centers supports a variety of classical rotating molecular configurations that are dynamically unstable.
Upon quantization within the lowest Landau level,
we find electronic eigenstates exhibiting pronounced spatial correlations associated with these unstable classical configurations,
accompanied by enhanced overlaps with the corresponding coherent states and pronounced wavepacket recurrences.
Our results demonstrate how unstable collective motion can scar many-body eigenstates
and thereby give rise to spatial order in interacting electron systems.

\section{Model and Classical Dynamics}

To investigate electron choreography,
we consider a finite cluster of \(N\) interacting electrons in two dimensions 
under a uniform perpendicular magnetic field.
The conservation of angular momentum under a magnetic field constrains the spatial extent of the electrons without a confining potential,
and the Coulomb interactions govern their dynamics.
The Hamiltonian is given by

\begin{equation}
 H=\sum_{i=1}^{N}\frac{[\bm p_i+e\bm A(\bm r_i)]^2}{2m}
   +g\sum_{i<j}\frac{1}{|\bm r_i-\bm r_j|},
   \label{eq:H}
\end{equation}
where $\bm r_i$ and $\bm p_i$ are the position and canonical momentum of the $i$th electron,
$\bm A(\bm r_i)=\frac{B}{2}(y_i,-x_i,0)$ is the vector potential in the symmetric gauge,
$m$ is the electron mass, $-e$ is the electron charge, and $g$ characterizes the strength of the Coulomb interaction.
We also denote the mechanical momentum of the $i$th electron as $\bm \pi_i = \bm p_i + e\bm A(\bm r_i)$.

We focus on the strong magnetic field regime of our system,
which considerably simplifies the electron dynamics~\cite{GirvinJach1983,MaksymEtAl2000,Yannouleas2004}.
A strong magnetic field separates electron motion into two distinct time scales: rapid cyclotron motion and slow collective motion driven by Coulomb interactions.
When the cyclotron radius $|\bm \pi_i|/(eB)$ is much smaller than the typical distance between electrons,
the electron dynamics can be effectively described by the motion of the guiding centers \cite{BoteroLeyvraz2016}.
We denote the guiding center of the $i$th electron as
$\bm R_i=\bm r_i-\frac{\bm{\hat z}\times \bm \pi_i}{eB}$,
so that the classical motion of the $i$th guiding center can be given by
\begin{equation}
  \frac{\mathrm{d}\bm R_i}{\mathrm{d}\tau} = \bm{\hat z} \times \frac{\partial V}{\partial \bm R_i},
  \label{eq:classical-eom}
\end{equation}
where $V=\sum_{j<k}\frac{1}{|\bm R_j-\bm R_k|}$ is the interaction potential divided by $g$,
and $\tau = \frac{g}{eB} t$ is the rescaled time.

\begin{figure}[t]
  \centering
  \includegraphics[width=\columnwidth]{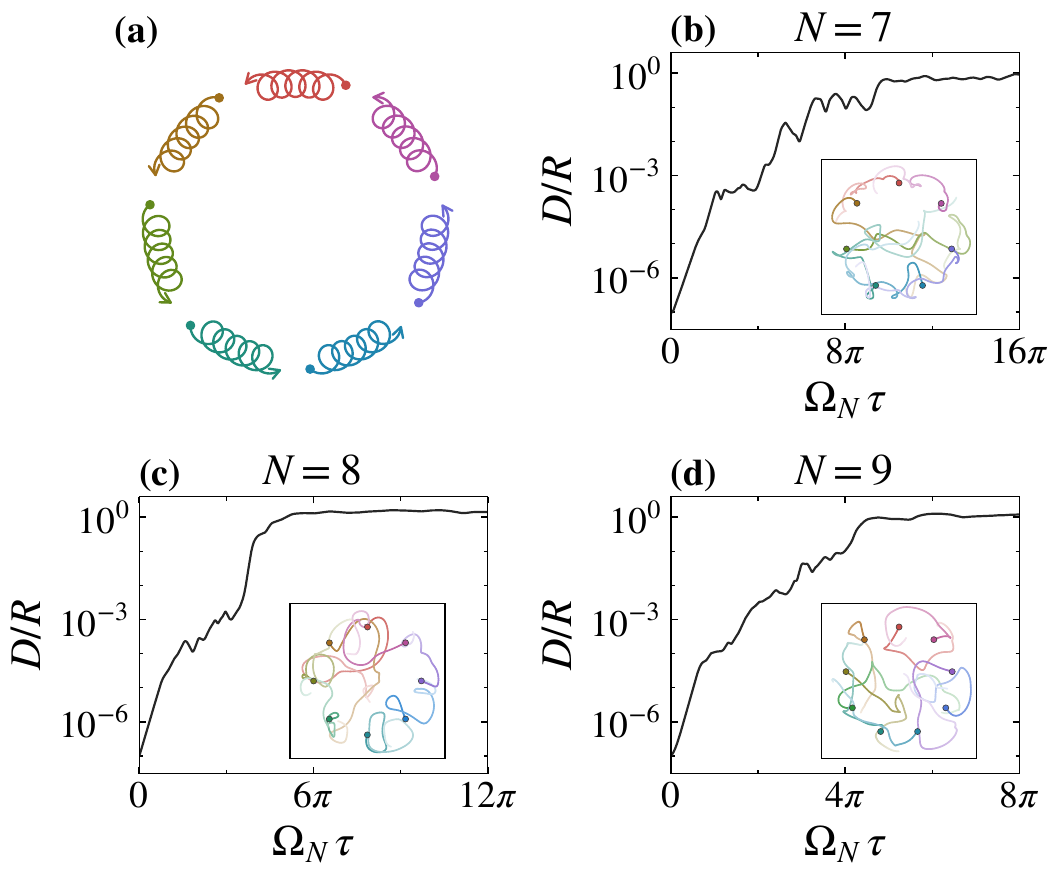}
  \caption{(a) Schematic diagram of the cyclotron motion of seven electrons whose guiding centers form a
    rotating regular heptagon.
    (b)--(d) Root-mean-square separation $D$ of two perturbed $N$-gon configurations for
    $N=7$, $8$, and $9$, respectively.
    The two states are chosen to have a small initial separation $D = 10^{-7} R$.
    Insets show one of the trajectories in a rotating frame with angular velocity $\Omega_N$.}
  \label{fig:classical-dynamics}
\end{figure}

In order to find quantum scars in this system,
it is important to first identify unstable classical periodic orbits.
One such family consists of rigidly rotating regular $N$-sided polygons ($N$-gons) of the guiding centers,
as is illustrated schematically in Fig.~\ref{fig:classical-dynamics}(a).
We denote the radius of the polygon as $R$,
and the angular frequency as $\Omega_N$, which is determined by $N$ and $R$.
These orbits are linearly unstable for $N \geq 6$, as is shown in the appendix.
In the analogous problem of identical point vortices with logarithmic interactions,
first studied by Lord Kelvin and J. J. Thomson~\cite{Kelvin1878,Thomson1883},
instability for a rotating regular polygon sets in at \(N=8\),
while the borderline case of \(N=7\) is nonlinearly stable~\cite{Kurakin2002}.

We also numerically investigate the dynamics of the perturbed $N$-gons.
We initialize two nearby perturbed configurations, evolve them according to the classical equations of motion in Eq.~\eqref{eq:classical-eom},
and calculate the root-mean-square separation between the two configurations,
$D=\bigl[N^{-1}\sum_{j=1}^{N}|\bm R_j^{(1)}-\bm R_j^{(2)}|^2\bigr]^{1/2}$.
The results for $N=7$, $8$, and $9$ are shown in Fig.~\ref{fig:classical-dynamics}(b)--(d),
where $D$ first grows exponentially and later saturates,
and the trajectories also show irregular behavior.
These results suggest chaotic dynamics near the $N$-gon configurations,
providing the classical setting for scarring in the corresponding quantum system~\cite{Heller1984}.



\section{Quantum Scarring}
After investigating the unstable periodic orbits in the classical system,
we turn our attention to the quantum mechanical problem.
We treat the electrons as spin-polarized fermions governed by the Hamiltonian in Eq.~\eqref{eq:H},
under a strong magnetic field.
We consider the strong-field limit where the cyclotron energy gap is much larger 
than the characteristic Coulomb interaction among the electrons, i.e.,
$
  g/l_B \ll \hbar \omega_c,
$
where $l_B=\sqrt{\hbar/(eB)}$ is the magnetic length and $\omega_c=eB/m$ is the cyclotron frequency.
In this limit, the interaction can be treated as a perturbation,
and we focus on the dynamics within the lowest Landau level (LLL).
To further simplify our analysis, we note that
the total angular momentum $\hat{L}_{\text{tot}}$ and the angular momentum of the center of mass $\hat{L}_{\text{c}}$
are both conserved quantities in this system.
In the following,
we focus on a subspace with $\hat{L}_{\text{c}} = 0$ and $\hat{L}_{\text{tot}} = M \hbar$,
whose eigenstates, $|\psi_i\rangle$, are obtained by exact diagonalization.
The large-$M$ limit corresponds to the semiclassical regime where the spatial extent of the electrons is much larger than $l_B$.

\begin{figure}[t]
  \centering
  \includegraphics[width=\columnwidth]{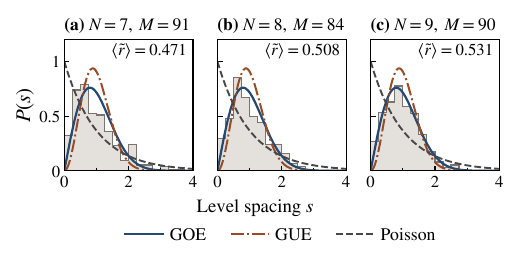}
  \caption{
    (a)--(c) Level-spacing distributions in three $(N,M)$ sectors.
    Each histogram is constructed from 300 consecutive eigenenergies near the polygonal scar candidate in the corresponding sector.
    The curves show theoretical predictions for the Gaussian orthogonal ensemble (GOE), Gaussian unitary ensemble (GUE), and Poisson statistics.
    $\langle\tilde r\rangle$ is the mean adjacent-gap ratio.
    }
  \label{fig:level-statistics}
\end{figure}

To characterize the chaotic nature of the system, we first investigate the level statistics.
We analyze the level statistics for $300$ consecutive eigenstates around the polygonal scar states to be discussed below.
The results are shown in Fig.~\ref{fig:level-statistics}(a)--(c) for the three subspaces considered, after unfolding the spectra.
The level-spacing distributions exhibit level repulsion, which is characteristic of chaotic systems.
As $N$ increases from $7$ to $9$,
the level statistics increasingly matches the Gaussian orthogonal ensemble (GOE) prediction.
The mean adjacent-gap ratio $\langle\tilde r\rangle$ also approaches the GOE value $0.531$~\cite{AtasEtAl2013}.

\begin{figure}[h]
  \centering
  \includegraphics[width=\columnwidth]{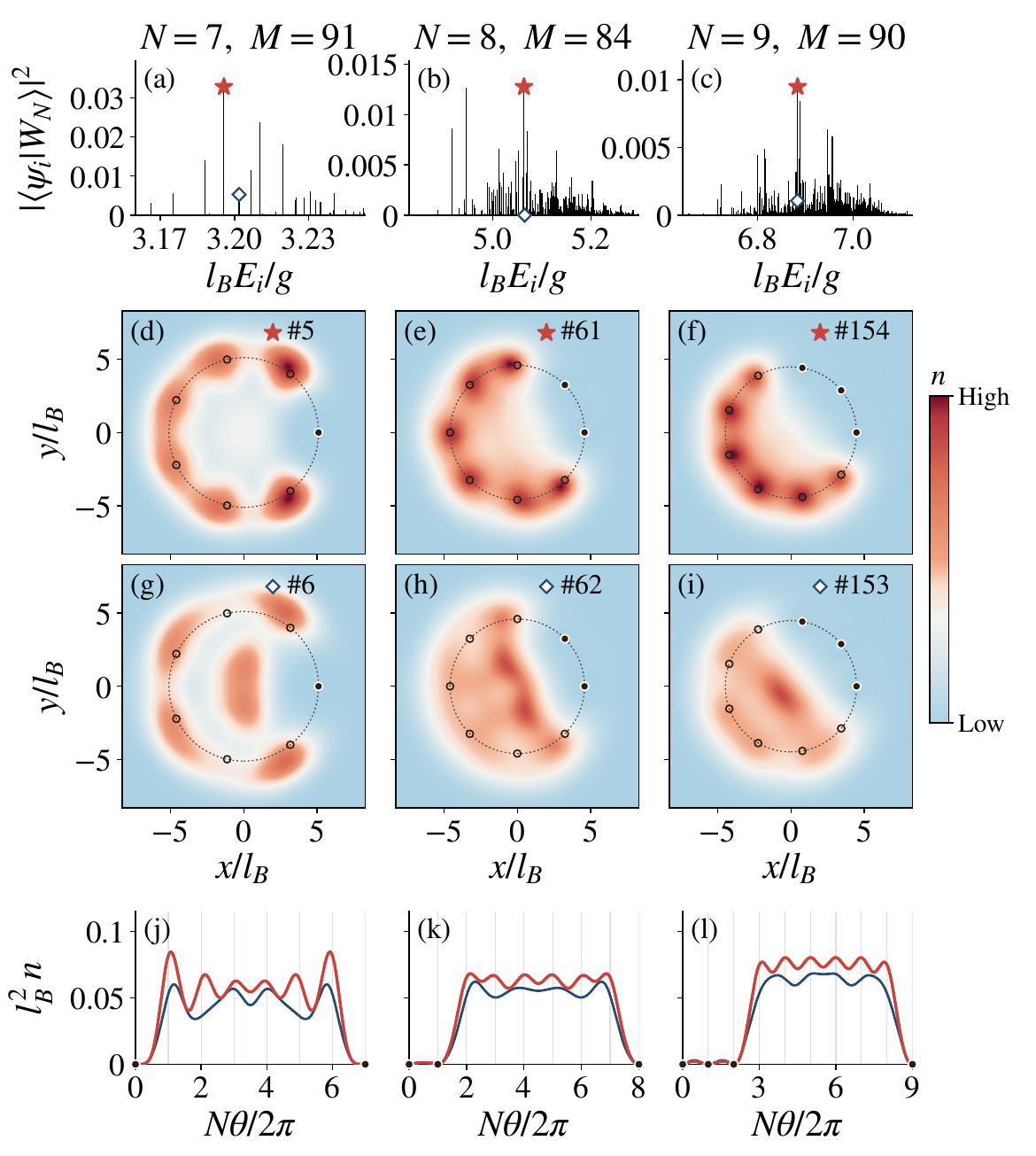}
  \caption{
    Overlaps with the polygonal coherent state and conditional electron densities for $N=7$, $8$, and $9$ (left to right).
    (a)--(c) Squared overlap $|\langle \psi_i|W_N\rangle|^2$ versus energy $E_i$ in units of $g/l_B$.
    (d)--(f) Conditional electron densities of the scarred states marked by stars in the overlap spectra,
    with $N-6$ electrons fixed at adjacent vertices of a regular polygon of radius $R_0$.
    Filled circles mark the fixed electrons and open circles mark the remaining polygon vertices.
    (g)--(i) The same densities of the nearby comparison states marked by diamonds in the overlap spectra.
    (j)--(l) Line cuts along the dotted circles of radius $R_0$ for the scarred (red) and comparison (blue) states.
    Integer values of $N\theta/(2\pi)$ mark the polygon vertices.}
  \label{fig:quantum-scarring}
\end{figure}

We now proceed to identify the scarred states.
To establish a correspondence between classical molecular configurations and quantum eigenstates, we construct a quantum reference state localized around the classical guiding centers.
This approach has been widely used in previous studies as a measure of quantum scars \cite{KeskiRahkonenEtAl2024,LuukkoEtAl2016,SimonottiEtAl1997,BiesEtAl2001}.
To construct the reference state, which we denote as $|W_{N}\rangle$, 
we take $N$ coherent LLL wavepackets centered at the vertices of a regular $N$-gon with radius $R_0$,
and construct the normalized Slater determinant from these wavepackets.
To identify scarred states, 
we calculate the squared overlap of each eigenstate with the reference state, $|\langle \psi_i|W_{N}\rangle|^2$.
Fermionic symmetry and rotational symmetry imply that $|W_{N}\rangle$ only has nonzero projection onto the subspaces with angular momenta
$
  M = N(N-1)/2 + kN,
$ with $k$ being a nonnegative integer.
This series of angular momenta is referred to as the magic angular momenta in previous ground-state studies~\cite{RuanEtAl1995,YannouleasLandman2002},
but here we focus on the study of scarred excited states in these angular momentum subspaces.
Figures~\ref{fig:quantum-scarring}(a)--(c) show the squared overlap $|\langle \psi_i|W_{N}\rangle|^2$
as a function of the eigenenergy $E_i$, in three representative subspaces with $(N,M)=(7,91),(8,84),(9,90)$.
A small number of states have enhanced overlap with the reference polygonal coherent state,
which indicates their scarring.

The conditional electron density allows us to visualize the underlying polygonal structure
in the correlations of the scarred states.
Because the states are eigenstates of total angular momentum,
their electron densities are rotationally symmetric.
In order to expose the polygonal structure in the scarred states, 
we investigated the conditional electron density
given that some electrons are located at specific positions,
which reveals the correlation between electrons in the many-body wavefunction.
Figure~\ref{fig:quantum-scarring}(d)--(f)
shows the conditional electron densities of scarred eigenstates
with $N=7,8,9$, where $N-6$ electrons are located at adjacent vertices of a regular $N$-gon.
The radius of the regular $N$-gon is chosen as $R_0=l_B\sqrt{2M/N}$, so that the classical angular momentum of the polygon matches $M\hbar$.
We see that the conditional electron densities exhibit pronounced peaks at the vertices of the polygon.
This can also be seen in the conditional electron density along a circle of radius $R_0$, which shows oscillatory peaks at the unpinned polygon vertices,
as in Fig.~\ref{fig:quantum-scarring}(j)--(l).
We would like to note that
scarred states can also show other features beyond the simple polygonal peaks,
since the probability density may be distributed far from the classical orbit, like single-particle scars \cite{Heller1984}.
In comparison, the nearby eigenstates shown in Figs. 3(g)--(i) do not exhibit such pronounced polygonal peaks.
The $N=7$ comparison state,
which lies close to the ground state in energy,
exhibits some spatial correlations but lacks the pronounced peaks characteristic of the heptagon scarred state.

\begin{figure}[t]
  \centering
  \includegraphics[width=\columnwidth]{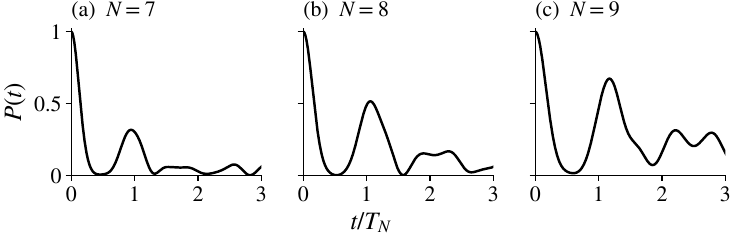}
  \caption{Short-time return probability $P(t)=|\langle\Psi(0)|\Psi(t)\rangle|^2$ of the initial state $|W_{N}\rangle$
    for (a) $N=7$, (b) $N=8$, and (c) $N=9$.
    Time is measured in units of $T_N$, the time required for the polygon to rotate by $2\pi/N$.}
  \label{fig:return-probability}
\end{figure}

Having identified signatures of unstable classical collective motion in stationary eigenstates,
we now investigate how the periodicity of this motion manifests itself in quantum wavepacket dynamics.
We study the return probability of wavepackets launched along the classical orbits,
which is a property often studied in quantum scars \cite{Heller1984,LuEtAl2025}.
We calculate the time evolution of the polygonal coherent state $|\Psi(t=0)\rangle=|W_{N}\rangle$,
with radius $R_0=3.5l_B$ for all three values of $N$.
Since the initial wavepacket has no definite angular momentum,
we expand it in eigenstates across multiple angular momentum sectors,
and evolve them according to their eigenenergies.
Then, we calculate the return probability,
$P(t) = |\langle \Psi(0)|\Psi(t)\rangle|^2$. 
As is shown in Fig.~\ref{fig:return-probability}, the wavepackets exhibit pronounced short-time recurrences
near the classical period $T_N$
corresponding to a rotation of the polygon by $2\pi/N$.
Such enhanced short-time recurrence around the classical period is characteristic of quantum scars \cite{Heller1984,LuEtAl2025}.

\section{Discussion and Conclusion}
We have identified many-body scars associated with rigidly rotating regular polygons of interacting electrons in the lowest Landau level.
We would like to note that this orbit can be viewed in a rotating frame as an unstable equilibrium configuration.
However, this view is not contradictory to the interpretation of the special eigenstates as quantum scars,
because they do show enhanced probability density around the unstable configuration, which is unexpected from a classical statistical distribution.
Quantum scars associated with unstable points have also been reported in previous studies \cite{JensenEtAl1989,KalinskiEberly1997}.

\begin{figure}[tbp]
  \centering
  \includegraphics[width=\columnwidth]{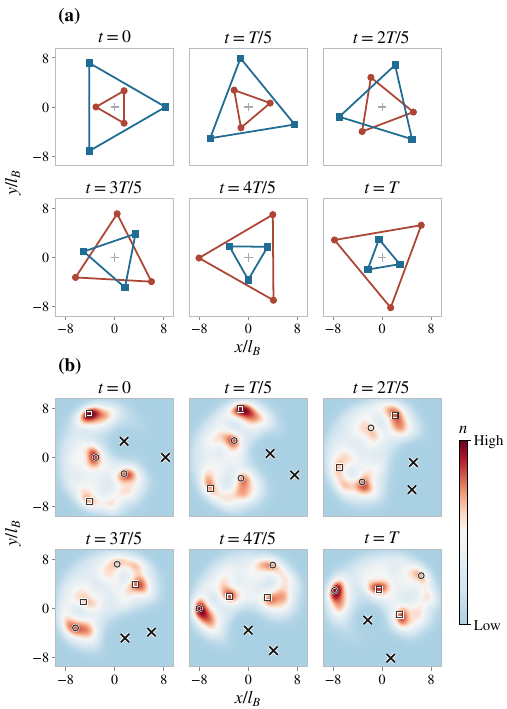}
  \caption{
    (a) A classical orbit of six electrons at regular intervals. The orbit is periodic up to particle exchange and overall rotation with period $T$.
    The electrons form two equilateral triangles whose radii and orientations change over time.
    (b) Conditional density of state 244 in the $M=117$ sector.
    At each indicated time, one electron is fixed at a vertex of each triangle (black crosses).
    Open circles and squares mark the four remaining classical sites.}
  \label{fig:radius-exchange}
\end{figure}

In addition, scarring can occur for periodic orbits beyond rigidly rotating regular polygons,
including those along which the electron arrangement changes shape over time.
Fig.~\ref{fig:radius-exchange}(a) shows one of these periodic orbits.
Along this orbit, six electrons form two equilateral triangles that rotate and change in size over time.
The electrons return to their initial configuration after one period, up to particle exchange and overall rotation.
Numerical stability analysis confirms that this orbit is unstable.
We also calculate the eigenstates for six electrons, and identify scarred states associated with this periodic orbit.
We calculate the conditional electron densities by fixing one electron on each triangle,
which reveal the rest of the electrons concentrated near the classical sites along the periodic orbit,
as is shown in Fig.~\ref{fig:radius-exchange}(b) for one of the scarred states.
Further properties of scarring, such as Husimi projections and wavepacket recurrence, are discussed in the appendix.

Studies of doubly excited helium have demonstrated how classical collective motion can shape electronic correlations~\cite{Yuh1981,Rost1991,Ezra1991,Tanner2000}.
Our findings bring this perspective into the context of quantum many-body scarring, where much of the recent research has focused on weak ergodicity breaking and quantum revivals~\cite{Bernien2017,Turner2018,Serbyn2021}.
Quantum scarring offers a route to spatial order rooted in the intrinsic nonlinear dynamics of interacting electrons.
From this perspective, quantum revivals may also manifest themselves as the recovery of spatial order amid chaotic many-body dynamics.



Our model can be directly related to semiconductor quantum dots with circular harmonic confinement.
Within the lowest Landau level, a harmonic confinement potential shifts all energies by the same amount within each angular momentum sector without changing the eigenstates.
The scarred eigenstates identified here should therefore persist in harmonically confined quantum dots in the strong-field limit.
Experiments have demonstrated real-space imaging of Wigner molecules in moiré materials, as well as spectroscopy and coherent control of Wigner molecules in semiconductor quantum dots~\cite{Li2024WignerMolecule,Kalliakos2008,Corrigan2021}.
These developments provide a promising experimental basis for probing multielectron scars.

Beyond finite electron systems, Wigner crystals offer another possible setting for exploring quantum scarring of collective electron motion.
It would be interesting to investigate whether signatures of scarring can emerge in the quantum states associated with nonlinear collective excitations of the electron lattice.
Recent advances in optical spectroscopy and control of Wigner crystals provide new opportunities to explore this possibility~\cite{Wang2026Wigner,Zhang2026Wigner}.

In conclusion, we have identified many-body scars arising from the choreography of interacting electrons in a strong magnetic field.
The geometry of unstable collective electron motion is reflected in the spatial correlations of quantum eigenstates,
while its periodicity manifests itself in enhanced wavepacket recurrences.
Scarring captures both rigid molecular rotation and periodic changes in molecular shape.
Our findings establish a direct connection between many-body scars 
and the collective motion of interacting particles in continuous space.

\begin{acknowledgments}
This project was supported by the National Science
Foundation (Grant No. 2403491). We are thankful for insightful discussions with Y. Xu.
\end{acknowledgments}

\bibliography{bibliography}

\end{document}